\documentclass[
floatfix,
aps,prx,
superscriptaddress,
longbibliography,
nofootinbib,
amsmath,
amssymb
]{revtex4-2}
\usepackage[dvipsnames]{xcolor}
\usepackage{graphicx}
\usepackage{dcolumn}
\usepackage{bm}
\usepackage{amsfonts,amssymb,amscd,amsmath,amsthm}
\usepackage{mathrsfs}
\usepackage{booktabs} 
\usepackage{enumerate}
\usepackage{dsfont}
\usepackage{physics}
\usepackage{makecell}
\usepackage{bbm}
\usepackage{tikz}
\usepackage{tabularx}
\usepackage{booktabs}
\usepackage[colorlinks = true]{hyperref}
\hypersetup{colorlinks=true, linkcolor=blue, citecolor=blue, urlcolor=black}
\usepackage{amsbsy, mathtools, changepage, cleveref}
\usepackage{microtype}

\usepackage{makecell}
\usepackage{framed}
\usepackage{multirow}
\usepackage{color}
\usepackage{comment}
\usepackage{faktor}
\usepackage[normalem]{ulem}
\usepackage{ragged2e} 

\usepackage[T1]{fontenc}
 
\makeatletter
\newtheorem*{rep@theorem}{\rep@title}
\newcommand{\newreptheorem}[2]{%
\newenvironment{rep#1}[1]{%
 \def\rep@title{#2 \ref{##1}}%
 \begin{rep@theorem}}%
 {\end{rep@theorem}}}
\makeatother

\newtheorem{theorem}{Theorem}

\newtheorem*{assumption*}{Assumption}

\usepackage{lineno}

\newcommand{\normH}[1]{{\left\vert\kern-0.25ex\left\vert\kern-0.25ex\left\vert #1
   \right\vert\kern-0.25ex\right\vert\kern-0.25ex\right\vert}}

\newcommand{\orcid}[1]{}

\begin{document}

\title{Parity-Filtered Many-Body Ising Network Synthesis by Digital-Analog Quantum Control}

\author{Yao Song\orcid{0000-0002-9258-0756}}
\affiliation{Shenzhen Institute for Quantum Science and Engineering, Southern University of Science and Technology, Shenzhen 518048, China}
\affiliation{International Quantum Academy, Shenzhen 518048, China}

\author{Hao-Jie Zhang\orcid{0009-0008-6072-2562}}
\affiliation{Shenzhen Institute for Quantum Science and Engineering, Southern University of Science and Technology, Shenzhen 518048, China}
\affiliation{International Quantum Academy, Shenzhen 518048, China}

\author{Xiu-Hao Deng\orcid{}}
\email{dengxiuhao@iqasz.cn}
\affiliation{International Quantum Academy, Shenzhen 518048, China}
\affiliation{Shenzhen Branch, Hefei National Laboratory, Shenzhen 518048, China}

\date{\today}


\begin{abstract}
Programmable higher-order interactions are essential for simulating exotic quantum matter, yet standard digital synthesis requires deep entangling-gate ladders scaling linearly with interaction order. 
To overcome this bottleneck, we propose a digital-analog protocol for spin-cluster arrays to synthesize structured many-body Ising networks. 
Exploiting the nuclear-configuration-dependent electron Zeeman splitting, we employ dual-pulse electron-spin-resonance (ESR) control to imprint programmable geometric phases onto target configurations. 
By leveraging antipodal configuration pairs, we introduce a Walsh-Hadamard parity-filtering mechanism to synthesize intra-cluster Ising networks with specific even or odd parity. 
For long-range order, we design a pulse-folded phase kickback sequence that transfers entangled electron phases to nuclear projectors, generating all-to-all inter-cluster interactions. 
Simultaneous addressing of antipodal configuration pairs restricts the inter-cluster interactions to an $\text{even} \otimes \text{even}$ backbone, while local geometric phases preserve selective control over intra-cluster parity sectors. 
Crucially, each collective kickback block has $\mathcal{O}(1)$ execution time with respect to the $Z$-string body order, bypassing the sequential depth bounds of standard digital compilation.
Finally, we validate this framework via lab-frame simulations on a $3+4$ spin-cluster system, showing that the parity-filtered structure and local compensation persist in the presence of ESR crosstalk and AC-Stark shifts.
By providing a direct route to dense, parity-filtered Ising networks, this architecture offers a structured platform for parity-filtered Floquet hypergraph models and related non-equilibrium quantum matter.
\end{abstract}

\maketitle

\section{Introduction}
\label{sec:intro}
Quantum simulation provides a general framework to reproduce complex, otherwise inaccessible quantum dynamics using well-controlled artificial quantum systems~\cite{lloyd1996universal,cirac2012goals,georgescu2014quantum,tacchino2020universal}. Digital quantum simulation (DQS) is the predominant approach due to its theoretical universality~\cite{lloyd1996universal}. However, when synthesizing the higher-order interactions required to explore exotic topological matter and complex classical energy landscapes, DQS encounters a substantial scalability bottleneck. Standard digital compilation decomposes each many-body interaction into a sequence of entangling gate ladders, where circuit depth and coherence errors scale linearly with the interaction body-order~\cite{nielsen2010quantum,welch2014diagonal,mansky2023decomposition,vandenberg2020circuit}. Analog quantum simulation (AQS) circumvents this term-by-term compilation overhead by exploiting native interactions~\cite{cirac2012goals,georgescu2014quantum}; nevertheless, the simulated interaction orders and coupling topologies are rigidly constrained by fixed hardware layouts, typically restricting them to low-body terms~\cite{blatt2012quantum,bloch2012quantum,houck2012chip}. To bridge this gap, digital-analog quantum simulation (DAQS) offers a hybrid alternative that combines programmable digital rotations with coherent analog background evolutions~\cite{parrarodriguez2020digital, bassler2025general}. Existing DAQS protocols, however, remain largely tailored for two-body architectures—such as superconducting processors or trapped ions~\cite{arrazola2016digital,lamata2017digital,gonzalezraya2021crossresonance}—and lack a systematic scaling principle to synthesize dense, generalized many-body networks without reverting to sequential gate compilation. Consequently, a unified control framework capable of natively generating structured many-body interactions without linear depth scaling remains an open challenge.

To break this scaling bottleneck, the quantum control paradigm must shift from sequential gate compilation to collective configuration-space projection. If a physical system exhibits a nuclear-configuration-dependent energy spectrum, configuration-resolved ESR implements a nuclear-configuration-conditioned electron rotation, providing an effective multi-controlled operation in the spectrally selective limit~\cite{fedorov2012implementation, kim2022high}. This provides a direct shortcut to address entire many-body configuration spaces simultaneously. Solid-state donor-spin devices, specifically phosphorus atoms embedded in silicon~\cite{kane1998silicon, edlbauer202511}, provide a prime physical implementation of this mechanism. Experimental progress has established this platform with single-shot electron readout, high-fidelity multi-spin control, and long coherence times, where nuclear spins act as stable memories and electrons function as controllable ancillas~\cite{morello2010singleshot,pla2012singleatom,pla2013nuclear,tyryshkin2012coherence,steger2012storage,muhonen2014storage}. In this architecture, the strong hyperfine interaction induces a distinct nuclear-configuration-dependent electron Zeeman splitting~\cite{buch2013clusters,hile2018addressable,laucht2015electrical}, so the resonance condition of a global electron-spin-resonance (ESR) pulse is set by the collective state of the surrounding nuclear cluster.

Building upon this native hardware projection, we propose a local control protocol that operates directly within the multi-spin configuration space. We employ a dual-pulse ESR control to imprint programmable geometric phases onto target nuclear-configuration projectors~\cite{berry1984quantal,aharonov1987phase,jones2000geometric,sjoqvist2012holonomic}. To mitigate the microwave hardware overhead associated with independently addressing all configuration coefficients, we introduce a form of symmetry engineering by collectively targeting antipodal configuration pairs. By applying identical microwave driving amplitudes to inversion-related configurations and varying only their relative microwave phases, a Walsh-Hadamard parity-filtering mechanism organizes the configuration-space dynamics into intra-cluster Ising networks with specific parity-even or parity-odd structures. Furthermore, symmetric driving naturally organizes off-resonant AC-Stark shifts~\cite{schuster2005ac}. Since these shifts are set by the drive amplitude, the crosstalk phases on non-targeted antipodal configurations form a parity-odd background. This background is symmetry-compatible with parity-odd Ising networks at leading order, while for parity-even targets it can be refocused by a nuclear spin-echo sequence~\cite{hahn1950echo,vandersypen2005nmr}, providing parity-selective error suppression.

To extend this local symmetry into a dense higher-order Ising structure across adjacent spin clusters, we design a pulse-folded phase-kickback sequence. This sequence uses the native, truncated longitudinal coupling (evolution under \(J_{\text{on}}\)) to generate a non-local entangled phase, which is subsequently kicked back to the products of nuclear-configuration projectors~\cite{kalra2014robust,he2019twoqubit,madzik2021conditional,stemp2024tomography}. By combining multi-tone addressing of antipodal configuration pairs with local geometric phase encoding, the resulting generator produces a cross-cluster interaction graph with an $\text{even} \otimes \text{even}$ structure, while the intra-cluster terms retain independent parity selectivity. The continuous tunability of the local geometric phases modulates the intra-cluster interaction strengths, whereas the analog kickback phases independently tune the cross-cluster hyperedges. This decoupled control enables calibrated compensation of kickback-induced local offsets generated by the inter-cluster entanglement. While the $\text{even} \otimes \text{even}$ backbone represents the most hardware-efficient configuration, the protocol remains applicable in principle to other cross-parity sectors—including $\text{odd} \otimes \text{even}$, $\text{even} \otimes \text{odd}$, and $\text{odd} \otimes \text{odd}$ networks—by sequentially addressing multiple trajectories and applying trajectory-selective sign configurations.

Because this framework collectively synthesizes entire families of many-body terms within the configuration space simultaneously, the protocol operates in $\mathcal{O}(1)$ time. This constant time complexity is independent of the target interaction body-order, bypassing the linear depth scaling limits of traditional DQS. We analytically derive the configuration-projector and Walsh representations for this architecture and validate the control loop via full lab-frame dynamical simulations on a $3+4$-nucleus spin-cluster system. The simulations explicitly incorporate coherent finite-pulse effects, including ESR crosstalk and AC-Stark shifts, and show that the analytical parity-filtering mechanism and the local compensation rules remain effective under these conditions.

The remainder of this article is organized as follows. Section~\ref{sec:model} introduces the physical model of the solid-state spin-cluster arrays and establishes the digital-analog control toolbox. Section~\ref{sec:intra_cluster} details the intra-cluster control protocol, demonstrating how dual-pulse ESR evolutions and antipodal symmetry engineering enable parity filtering of the dense Ising network. Section~\ref{sec:inter_cluster} extends this framework to generate non-local inter-cluster entanglement via a pulse-folded phase-kickback sequence. Section~\ref{sec:ising_synthesis} synthesizes these primitives to analyze the resulting many-body Ising networks, detailing the native $\text{even} \otimes \text{even}$ interaction graph, the local compensation rules, and the overall resource scaling. Section~\ref{sec:numerical_validation} presents full lab-frame numerical simulations of a $3+4$ spin-cluster system, testing the parity-filtering mechanism, inter-cluster phase kickback, and local compensation under coherent finite-pulse effects. Finally, Section~\ref{sec:conclusion} summarizes our findings and outlines future prospects.

\begin{figure}
    \centering
    \includegraphics[width=1.0\textwidth]{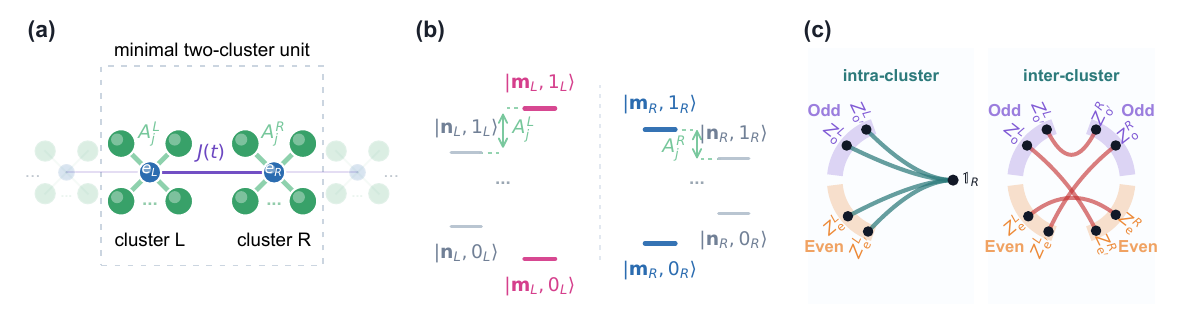}
    \caption{
\textbf{Electron-spin-resonance (ESR)-addressable cluster-array platform and synthesis modes.}
(a) Cluster-array schematic with a highlighted minimal two-cluster unit. Each cluster contains an electron ancilla $e_\mu$ coupled to a local nuclear-spin register through hyperfine interactions $A_j^\mu$, and neighboring electrons are connected by a tunable $J(t)$.
(b) Configuration-resolved ESR energy structure in the $J_{\text{off}}$ limit. Local hyperfine \(A_j^L\) and \(A_j^R\) separate target configurations \(\mathbf{m}_L,\mathbf{m}_R\) from non-target configurations \(\mathbf{n}_\mu\) in the two clusters.
(c) Chord-diagram for the Ising-network representation. Nodes denote Pauli-\(Z\) string sectors rather than individual nuclear spins. A cluster-local string is represented as an identity-leg term, e.g., $\mathcal{Z}_{\vec v}^{(L)} \mathbb{I}_R$, whereas a genuine inter-cluster hyperedge connects non-identity sectors on both clusters, \(\mathcal Z_{\vec v_L}^{(L)}\mathcal Z_{\vec v_R}^{(R)}\). Purple(orange) arcs indicate parity-odd(even) \(Z\)-string sectors, respectively.
}

    \label{fig:cluster_array_roadmap}
\end{figure}

\section{Physical Model and the Digital-Analog Toolbox}
\label{sec:model}

We consider weakly coupled spin clusters in which each cluster \(\mu\) contains an electron ancilla \(e_\mu\) and a register of \(N_\mu\) nuclear spins~\cite{edlbauer202511}. Phosphorus donors in silicon provide the motivating hardware platform, as both electron and nuclear degrees of freedom can be coherently controlled in nanoelectronic devices~\cite{kane1998silicon,morello2010singleshot,pla2012singleatom,pla2013nuclear,muhonen2014storage}. The minimal two-cluster unit is shown in figure~\ref{fig:cluster_array_roadmap}(a), and figure~\ref{fig:cluster_array_roadmap}(b) illustrates the unperturbed ESR spectrum used for configuration-selective control. We focus on a bipartite subsystem composed of clusters \(L\) and \(R\). To streamline the many-body mapping and maintain mathematical consistency with the Walsh-Hadamard expansion in subsequent sections, we formulate the entire Hamiltonian using Pauli operators (\(X, Y, Z\)), absorbing the spin-\(1/2\) factors directly into the coupling coefficients. The lab-frame Hamiltonian is
\begin{equation}
\label{eq:lab_hamil}
    \mathcal{H}_{\text{lab}}(t) = \mathcal{H}_0 + \mathcal{H}_{\text{HF}} + \mathcal{H}_{\text{ex}}(t) + \mathcal{H}_{\text{ctrl}}(t).
\end{equation}

The static term $\mathcal{H}_0$ encompasses the bare Zeeman energies under a static magnetic field $B_0$ applied along the $z$-axis
\begin{equation}
    \mathcal{H}_0 = \sum_{\mu \in \{L, R\}} \frac{\omega_{e}}{2} Z_e^\mu - \sum_{\mu \in \{L, R\}} \sum_{j=1}^{N_\mu} \frac{\omega_{n,j}^\mu}{2} Z_j^\mu,
\end{equation}
where \(\omega_e\) is the common electron Larmor frequency and \(\omega_{n,j}^\mu\) are the nuclear Larmor frequencies. 

The term $\mathcal{H}_{\text{HF}}$ represents the intra-cluster hyperfine coupling. Given the large detuning between the electron and nuclear spins ($|\omega_{e} - \omega_{n,j}^\mu| \gg A_j^\mu$), the non-secular transverse flip-flop interactions are strongly suppressed~\cite{bravyi2011schrieffer}. The leading term is therefore truncated to the purely longitudinal hyperfine coupling
\begin{equation}
    \mathcal{H}_{\text{HF}} \approx \sum_{\mu \in \{L, R\}} Z_e^\mu \sum_{j=1}^{N_\mu} \frac{A_j^\mu}{4} Z_j^\mu,
\end{equation}
where $A_j^\mu$ is the isotropic hyperfine coupling constant for the $j$-th nucleus in cluster $\mu$. 

A gate-voltage-tunable inter-electron Heisenberg interaction provides inter-cluster connectivity~\cite{kranz2023high}
\begin{equation}
    \mathcal{H}_{\text{ex}}(t) = \frac{J(t)}{4} \left( X_e^L X_e^R + Y_e^L Y_e^R + Z_e^L Z_e^R \right).
\end{equation}
Finally, local programmability is introduced via global transverse microwave drives applied to the electrons
\begin{equation}
    \mathcal{H}_{\text{ctrl}}(t) = \Omega(t) \cos(\omega_{d} t - \phi_c) ( X_e^L + X_e^R ),
\end{equation}
where $\Omega(t)$ is the controllable Rabi envelope, $\omega_{d}$ is the carrier frequency, and $\phi_c$ is the programmable microwave phase.

This native hyperfine coupling dictates the system's energy landscape. For a fixed nuclear configuration \(\mathbf m_\mu=(m_1^\mu,\ldots,m_{N_\mu}^\mu)\), where \(m_j^\mu=\pm1\) is the eigenvalue of the Pauli operator \(Z_j^\mu\), the electron transition experiences a configuration-dependent Zeeman splitting. The effective ESR frequency is shifted to
\begin{equation}
    \tilde{\omega}_{e}^{\mu}(\mathbf m_\mu) = \omega_e+\Delta_{\mathbf m_\mu}, \qquad \Delta_{\mathbf m_\mu} = \sum_{j=1}^{N_\mu} a_j^\mu m_j^\mu,
\end{equation}
where \(a_j^\mu \equiv A_j^\mu/2\) fundamentally defines the spectral resolution, as illustrated in figure~\ref{fig:cluster_array_roadmap}(b). This property produces a finely structured, configuration-resolved ESR line for each nuclear state~\cite{buch2013clusters,hile2018addressable}. Rather than treating this dense spectrum as parasitic broadening, we utilize it as a calibrated analog resource to achieve addressable control within the multi-spin configuration space.

\subsection{The Digital-Analog Control Toolbox}

To isolate the programmable dynamics from the high-frequency driving, we move to the standard electron-nuclear rotating frame defined by the microwave carrier frequency \(\omega_d\) and the nuclear Larmor frequencies \(\omega_{n,j}^\mu\). Invoking the rotating-wave approximation (RWA) to eliminate fast-oscillating terms, we cleanly partition the effective Hamiltonian into a hybrid digital-analog toolbox
\begin{equation}
    \mathcal{H}_{\text{rot}}(t) = \mathcal{H}_{\text{analog}} + \mathcal{H}_{\text{digital}}(t).
    \label{eq:H_rot}
\end{equation}

The \textbf{analog toolbox} encapsulates the native longitudinal fields and inter-cluster couplings
\begin{equation}
    \mathcal{H}_{\text{analog}} = \sum_{\mu} \frac{\delta_{e}}{2} Z_e^\mu + \sum_{\mu} Z_e^\mu \left( \sum_j \frac{a_j^\mu}{2} Z_j^\mu \right) + \mathcal{H}_{\text{ex}}'(t),
\end{equation}
where \(\delta_e=\omega_e-\omega_d\) is the baseline electron detuning. The term \(\mathcal{H}_{\text{ex}}'(t)\) represents the inter-electron interaction transformed into the rotating frame. During local configuration-selective ESR operations, we set \(J(t)=J_{\text{off}}\simeq0\), so each ESR line is resolved by its local nuclear configuration. To generate inter-cluster entanglement (detailed in section~\ref{sec:inter_cluster}), the interaction is pulsed to \(J_{\text{on}}\). In the large-detuning regime, the transverse flip-flop channels (\(X_e^L X_e^R + Y_e^L Y_e^R\)) are suppressed~\cite{bravyi2011schrieffer}. The interaction is thus perturbatively reduced to a native, truncated longitudinal coupling
\begin{equation}
    \mathcal{H}_{\text{ex}}'(t) \approx \frac{J_{\text{on}}}{4} Z_e^L Z_e^R,
\end{equation}
where the overall \(1/4\) factor naturally emerges from the Pauli representation.

Conversely, the \textbf{digital toolbox} provides the programmable microwave operations, enabling coherent transitions within the target configuration space
\begin{equation}
    \mathcal{H}_{\text{digital}}(t) = \frac{\Omega(t)}{2} \sum_{\mu} ( X_e^\mu \cos\phi_c - Y_e^\mu \sin\phi_c ).
\end{equation}
While this control Hamiltonian is intentionally written as a global ESR drive acting on the electron ancillas~\cite{laucht2015electrical}, spatial-local precision is inherently achieved spectrally. The local configuration-dependent detuning \(\Delta_{\mathbf m_\mu}\) natively acts as a hardware-level configuration projector, allowing the carrier frequency (or a multi-tone waveform) to address specific target transitions.

Equation \eqref{eq:H_rot} establishes the operational substrate of our protocol. The analog truncated longitudinal couplings and configuration-resolved ESR spectra natively define the many-body landscape, while the digital handles \((\Omega, \phi_c, \omega_d)\) provide the selective intervention to engineer structured geometric phases and phase-kickback operations on the nuclear-spin registers.

\section{Intra-Cluster Control: Symmetry Engineering via Geometric Phases}
\label{sec:intra_cluster}

\begin{figure}[tph]
    \centering
    \includegraphics[width=0.95\textwidth]{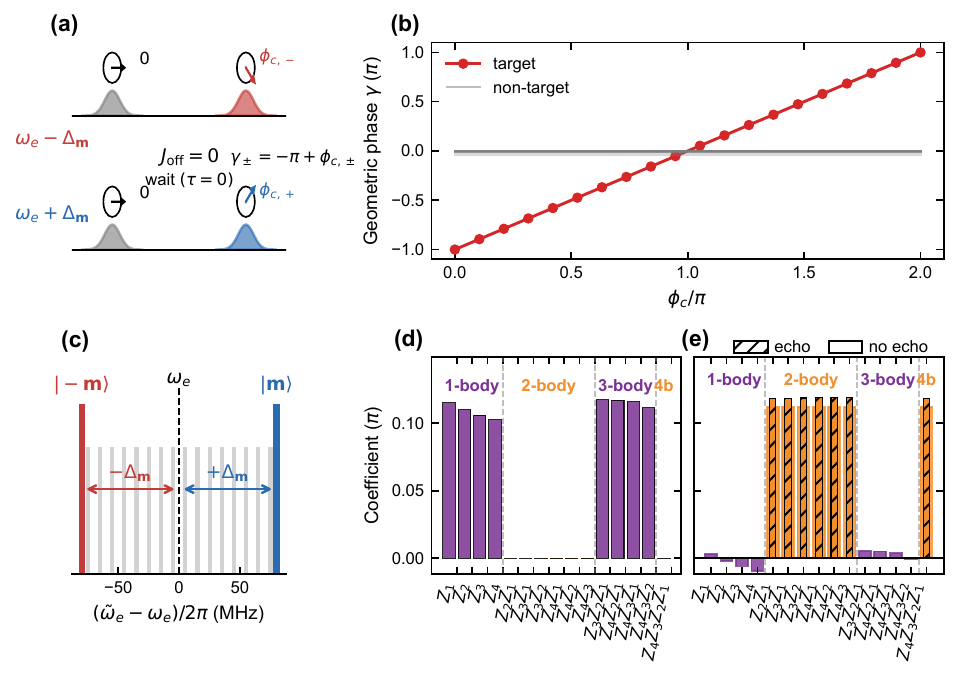}
    \caption{\textbf{Configuration-selective geometric phases and parity selection within one cluster.}
    (a) Dual-pulse ESR driving of an antipodal configuration pair. Two resonant \(\pi\)-pulses imprint programmable phases \(\gamma_+\) and \(\gamma_-\) on the ESR transitions at \(\omega_e+\Delta_{\mathbf m}\) and \(\omega_e-\Delta_{\mathbf m}\), respectively, with \(J_{\rm off}=0\) and $\tau=0$ during the pulse sequence.
    (b) Accumulated geometric phase versus microwave phase \(\phi_c\). The target nuclear configuration follows the programmed cyclic phase, while the gray curves are dynamical AC-Stark phases on non-target configurations.
    (c) Spectral-inversion relation of the ESR spectrum. The antipodal configurations \(\ket{\mathbf m}\) and \(\ket{-\mathbf m}\) appear at equal and opposite detunings, \(\Delta_{-\mathbf m}=-\Delta_{\mathbf m}\), around the bare electron frequency \(\omega_e\).
    (d) Antisymmetric phase assignment, \(\gamma_+=-\gamma_-\), which projects the effective Hamiltonian onto the parity-odd \(Z\)-string sector.
    (e) Symmetric phase assignment, \(\gamma_+=\gamma_-\), for parity-even \(Z\)-string synthesis. The hatched bars show the echo-protected result, while the unhatched bars show the result without echo. The simulation data presented here correspond to cluster $R$, using the physical parameters detailed in section~\ref{sec:numerical_validation} and table~\ref{tab:simulation_parameters}.
    }
    \label{fig:parity_engineering}
\end{figure}

To construct the cross-cluster interaction graph, we must first engineer the local many-body building blocks within an isolated cluster ($J(t) = J_{\text{off}} \simeq 0$). We focus on the right cluster $R$ as our canonical example and suppress the cluster label for brevity throughout this section. In this isolated regime, global microwave pulses can spectrally address the configuration-resolved ESR lines to imprint programmable geometric phases. The relevant symmetry structure emerges not from arbitrary phase assignments, but from targeted symmetry engineering. By intentionally targeting the antipodal configuration pairs, we introduce a Walsh-Hadamard parity-filtering mechanism. As summarized in figure~\ref{fig:parity_engineering}, this approach organizes the configuration-space dynamics into structured, parity-selected local potentials, laying the foundation for the full network synthesis.

\subsection{Configuration-Selective Geometric Phases}

As established in section~\ref{sec:model}, the native hyperfine coupling induces a configuration-dependent Zeeman splitting, $\Delta_{\mathbf{m}} = \sum_{j=1}^{N} a_j m_j$. This finely structured ESR spectrum exhibits a native spectral-inversion symmetry around the bare resonance: $\Delta_{-\mathbf{m}} = -\Delta_{\mathbf{m}}$, owing to the $\pm 1$ eigenvalues of the nuclear Pauli-$Z$ operators (see figure~\ref{fig:parity_engineering}(c)). For any microscopic configuration $\ket{\mathbf{m}}$, there intrinsically exists an antipodal configuration $\ket{-\mathbf{m}}$ that produces the opposite frequency shift.

We exploit this addressable spectrum using the dual-pulse sequence shown in figure~\ref{fig:parity_engineering}(a) to drive a frequency-selective cyclic evolution of the electron. An initial $X$-axis $\pi$-pulse excites the electron, and after a free evolution (here $\tau=0, J_{\text{off}}=0$), a second $\pi$-pulse with a programmable phase $\phi_c$ returns it to the ground state. When the microwave carrier is resonant with $\omega_e + \Delta_{\mathbf{m}}$, this closed $2\pi$ trajectory imprints a continuous geometric phase $\gamma = -\pi + \phi_c$ exclusively onto the targeted nuclear configuration, as verified in figure~\ref{fig:parity_engineering}(b). The resulting unitary operator acting on the nuclear data register is an effective phase gate
\begin{equation}
    V(\gamma, \mathbf{m}) = \exp(i \gamma P_{\mathbf{m}}),
\end{equation} 
where $P_{\mathbf{m}} = \ket{\mathbf{m}}\bra{\mathbf{m}}$ is the configuration projector. In a time-averaged Floquet picture with cycle $T_F$, this synthesizes the local potential~\cite{blanes2009magnus, bukov2015highfrequency, eckardt2015highfrequency}
\begin{equation}
    \mathcal{H}_{\text{loc}} = - \frac{\gamma}{T_F} P_{\mathbf{m}}.
\end{equation}

If all $2^{N_L}$ ESR lines were addressed independently via an exponentially large multi-tone waveform, one could synthesize an arbitrary diagonal unitary, $V = \exp(i \sum_\mathbf{m} \gamma_\mathbf{m} P_{\mathbf{m}})$. However, this brute-force approach requires exponential resources, leading to severe spectral crowding and prohibitive waveform-compilation overheads. To establish a hardware-efficient framework, we abandon arbitrary coefficient synthesis. Instead, we collectively target antipodal configuration pairs to implement symmetry engineering, synthesizing a highly structured, parity-filtered effective Hamiltonian.

\subsection{Walsh-Hadamard Parity-Filtering Mechanism}
\label{subsec:parity_synthesis}

The parity-selection mechanism follows when we simultaneously target an antipodal configuration pair, $\ket{\mathbf{m}}$ and $\ket{-\mathbf{m}}$, assigning them independent geometric phases $\gamma_+$ and $\gamma_-$ (see figure~\ref{fig:parity_engineering}(a)). The synthesized local Hamiltonian is
\begin{equation}
    \mathcal{H}_{\text{loc}} = - \frac{1}{T_F} ( \gamma_+ P_{\mathbf{m}} + \gamma_- P_{-\mathbf{m}} ).
    \label{eq:H_loc_raw}
\end{equation}

To elucidate the higher-order many-body interactions, we map the projectors into the Pauli-$Z$ basis using the Walsh-Hadamard transform~\cite{o2014analysis}. A single projector expands into a linear combination of all $2^{N_L}$ Pauli-$Z$ strings
\begin{equation}
    P_{\mathbf{m}} = \frac{1}{2^{N_L}} \sum_{\vec{v} \in \{0,1\}^{N_L}} C_{\vec{v}} \mathcal{Z}_{\vec{v}},
    \label{eq:WH_transform}
\end{equation}
where $C_{\vec{v}} = \prod_{j=1}^{N_L} m_j^{v_j}$ determines the sign, and $\mathcal{Z}_{\vec{v}} = \prod_{j=1}^{N_L} (Z_j)^{v_j}$ is the $k$-body $Z$-string with interaction body-order $k = |\vec{v}| = \sum_j v_j$. 

Under global configuration inversion $\mathbf{m} \rightarrow -\mathbf{m}$, the coefficient of each $\mathcal{Z}_{\vec{v}}$ string acquires a Hamming-weight parity factor $(-1)^{|\vec{v}|}$. Consequently, strings with an even Hamming weight ($k=0,2,4,\dots$) are invariant, forming the parity-even $Z$-string sector, whereas strings with an odd Hamming weight ($k=1,3,5,\dots$) flip signs, forming the parity-odd sector. The antipodal projector thus expands as
\begin{equation}
    P_{-\mathbf{m}} = \frac{1}{2^{N_L}} \sum_{\vec{v}} (-1)^{|\vec{v}|} C_{\vec{v}} \mathcal{Z}_{\vec{v}}.
    \label{eq:WH_antipodal}
\end{equation}

Substituting equations~\eqref{eq:WH_transform} and \eqref{eq:WH_antipodal} into \eqref{eq:H_loc_raw}, the paired dual-pulse drive projects the effective many-body Hamiltonian into
\begin{equation}
    \mathcal{H}_{\text{loc}} = - \frac{1}{T_F 2^{N_L}} \sum_{\vec{v}} \left[ \gamma_+ + (-1)^{|\vec{v}|} \gamma_- \right] C_{\vec{v}} \mathcal{Z}_{\vec{v}}.
    \label{eq:H_loc_filtered}
\end{equation}

Equation~\eqref{eq:H_loc_filtered} establishes a rigid parity-selection rule. By tuning the relative digital microwave phases, we natively filter the $2^{N_L}$-dimensional Hilbert space into pure odd/even parity sectors. However, in a dense spectrum, non-targeted configurations $\ket{\mathbf{n}}$ inevitably experience off-resonant driving, accumulating a parasitic AC-Stark dynamical phase $\phi_{\text{AC}}(\mathbf{n})\propto \Omega^2/\Delta$~\cite{schuster2005ac}. To leading order, the symmetric driving amplitudes ensure that these crosstalk phases naturally obey an inversion-antisymmetric relation: $\phi_{\text{AC}}(-\mathbf{n}) \approx -\phi_{\text{AC}}(\mathbf{n})$. Because this phase inherently patterns a parity-odd landscape (derived in Appendix~\ref{app:ac_stark_walsh}), it dictates how we must manage errors during synthesis.

\paragraph{Parity-Odd $Z$-String Sector Synthesis:} 
Employing an antisymmetric phase assignment ($\gamma_+ = -\gamma_- = \gamma_0$) algebraically cancels all parity-even programmed terms in equation~\eqref{eq:H_loc_filtered}. Because the leading AC-Stark background shares this inversion-antisymmetric property, the crosstalk contributes to the same targeted symmetry sector at leading order. The synthesized intra-cluster Hamiltonian is therefore tailored into a parity-odd Ising network (see figure~\ref{fig:parity_engineering}(d))
\begin{equation}
    \mathcal{H}_{\text{odd}} = - \frac{2\gamma_0}{T_F 2^{N_L}} \sum_{\substack{\vec{v}\\|\vec{v}|\,\mathrm{odd}}} C_{\vec{v}} \mathcal{Z}_{\vec{v}} + \mathcal{H}_{\text{AC}}^{\text{odd}},
\end{equation}
where $\mathcal{H}_{\text{AC}}^{\text{odd}} = \sum_{|\vec{v}|\,\mathrm{odd}} h_{\vec{v}}^{\text{AC}} \mathcal{Z}_{\vec{v}}$ absorbs the parity-odd projection of the AC-Stark background. This generates one-body ($Z_i$) and higher odd-body Ising interactions while suppressing leakage into the even sector.

\paragraph{Parity-Even $Z$-String Sector Synthesis and Nuclear Spin-Echo:} 
Conversely, a symmetric phase assignment ($\gamma_+ = \gamma_- = \gamma_0$) cancels the programmed parity-odd terms within the ideal projector model according to equation~\eqref{eq:H_loc_filtered}. However, the unavoidable inversion-antisymmetric AC-Stark crosstalk would inject spurious parity-odd errors into this targeted even sector. To refocus this leading leakage, we concatenate the driving into a nuclear spin-echo sequence~\cite{hahn1950echo,vandersypen2005nmr}: (1) symmetric dual-pulse drive; (2) global nuclear $\pi$-pulse ($\ket{\mathbf{n}} \leftrightarrow \ket{-\mathbf{n}}$); (3) identical dual-pulse drive; (4) global nuclear $\pi$-pulse. 

Because the target geometric phases are symmetrically assigned, they accumulate constructively. In contrast, the inversion-antisymmetric AC-Stark shift refocuses to leading order: $\phi_{\text{AC}}(\mathbf{n}) + \phi_{\text{AC}}(-\mathbf{n}) \approx 0$. After discarding the global identity phase, this physical control loop suppresses the leading parity-odd leakage, yielding a parity-even network over the echo cycle $T_F^{\text{echo}}$ (see figure~\ref{fig:parity_engineering}(e))
\begin{equation}
    \mathcal{H}_{\text{even}} = - \frac{2\gamma_{\text{echo}}}{T_F^{\text{echo}} 2^{N_L}} \sum_{\substack{\vec{v}\neq \vec{0}\\|\vec{v}|\,\mathrm{even}}} C_{\vec{v}} \mathcal{Z}_{\vec{v}},
\end{equation}
where $\gamma_{\text{echo}} = 2\gamma_0$. This sequence synthesizes two-body ($Z_i Z_j$), four-body ($Z_i Z_j Z_k Z_l$), and higher even-body interactions. The role of the echo sequence is quantitatively tested in figure~\ref{fig:parity_engineering}(e), showing the suppression of the leading parity-odd error. 

In this ideal parity-filtered limit, the dense configuration-resolved spectrum is recast from a source of parasitic crosstalk into an engineered analog resource for constructing structured many-body potentials.

\section{Inter-Cluster Entanglement by Pulse-Folded Phase Kickback}
\label{sec:inter_cluster}

To synthesize the cross-cluster interaction graph, we must entangle the isolated local potentials engineered in section~\ref{sec:intra_cluster}. In standard digital quantum simulation, generating a non-local \(k\)-body Pauli interaction, such as \(Z_1^LZ_2^L\otimes Z_3^RZ_4^R\), requires a deep ladder of CNOT or CZ gates to compute the string parity onto an ancilla, followed by a phase rotation and uncomputation~\cite{mansky2023decomposition,vandenberg2020circuit}. This term-by-term compilation implies that the entangling-gate overhead scales strongly with both the body order \(k\) and the density of the network.

\begin{figure}[t]
    \centering
    \includegraphics[width=1.0\textwidth]{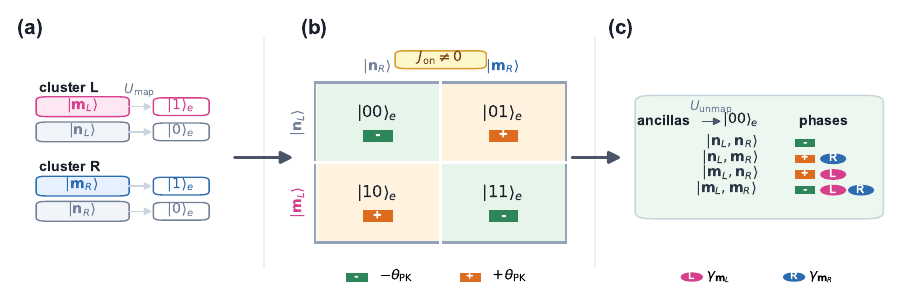}
    \caption{
    \textbf{Pulse-folded phase-kickback primitive for inter-cluster Ising-network synthesis.}
    (a) Configuration-selective mapping \(U_{\rm map}\). The target nuclear configurations
    \(\ket{\mathbf m_L}\) and \(\ket{\mathbf m_R}\) are mapped to the electron-ancilla state
    \(\ket{1}_e\), while the non-target configurations \(\ket{\mathbf n_L}\) and
    \(\ket{\mathbf n_R}\) remain in \(\ket{0}_e\).
    (b) Entangled phase accumulation during the interaction window with
    \(J_{\rm on}\neq0\). In the large-detuning regime, the transverse flip-flop channel is
    off-resonant and the longitudinal \(Z_e^L Z_e^R\) component imprints opposite
    kickback phases on the four electron subspaces:
    \(\ket{00}_e\) and \(\ket{11}_e\) acquire \(-\theta_{\rm PK}\), whereas
    \(\ket{01}_e\) and \(\ket{10}_e\) acquire \(+\theta_{\rm PK}\).
    (c) Phase kickback \(U_{\rm unmap}\). The electron ancillas are reset to
    \(\ket{00}_e\), while the kickback phases $\theta_{\text{PK}}$ and the local geometric phases
    \(\gamma_{\mathbf m_L}\) and \(\gamma_{\mathbf m_R}\) are folded back onto the corresponding nuclear
    configurations. Pink and blue tokens denote the local geometric phases associated
    with the target configurations in clusters \(L\) and \(R\), respectively; green and orange
    tokens denote the \(-\theta_{\rm PK}\) and \(+\theta_{\rm PK}\) kickback phases.
    }
    \label{fig:phase_kickback}
\end{figure}

To bypass this scaling bottleneck, we transition to a collective synthesis scheme operating in \(\mathcal{O}(1)\) time. Instead of digitally accumulating parity spin-by-spin, we utilize configuration addressing to map entire nuclear configurations directly onto the electron ancillas. A gate-voltage-pulsed interaction then drives the analog evolution under \(J_{\text{on}}\), which imparts an entangled phase. Crucially, rather than executing separate circuits for local phases and non-local entanglement, we merge them into a single pulse-folded phase-kickback sequence. As illustrated in figure~\ref{fig:phase_kickback}, the analog kickback phase is folded directly between the mapping and unmapping ESR pulses, combining local symmetry engineering with genuine inter-cluster entanglement.

\subsection{Pulse-Folded Phase-Kickback Sequence}

We consider a bipartite subsystem (clusters $L$ and $R$) connected by the tunable Heisenberg interaction between electrons~\cite{fogarty2018integrated}. We define the projectors onto the targeted nuclear configurations as $P_{\mathbf{m}_L}$ and $P_{\mathbf{m}_R}$. The system is initialized with both electron ancillas in the ground state, $\ket{\Psi(0)} = \ket{00}_e \otimes \ket{\psi}_{\text{nuc}}$.

We define one mapping, analog evolution, and unmapping operation as a phase-kickback block (see figure~\ref{fig:phase_kickback}), with duration
\begin{equation}
    T_{\rm block} = 2T_\pi + \tau.
    \label{eq:block_time}
\end{equation}
Several blocks may be concatenated to implement combinatorial phase encoding (detailed in section~\ref{sec:ising_synthesis}). A single block comprises three steps:

\paragraph{Step 1: Digital Mapping.} 
With the inter-cluster interaction deactivated (\(J(t)=J_{\text{off}}\simeq0\)), we apply a global ESR \(\pi\)-pulse whose frequency components are spectrally resonant with the addressed configurations. In the ideal spectrally selective limit, where off-resonant population transfer is neglected, the conditional unitary operator is
\begin{equation}
    U_{\text{map}} =
    \bigotimes_{\mu=L,R}
    \left[
    R_x^\mu(\pi) \otimes P_{\mathbf{m}_\mu}
    + \mathbb{I}_e^\mu \otimes (\mathbb{I}_{n}^{\mu} - P_{\mathbf{m}_\mu})
    \right],
\end{equation}
where $R_x^\mu(\pi) = \exp(-i\pi X_e^\mu/2)$. This addressing control pulse flips both electrons from \(\ket{0}_e\) to \(-i\ket{1}_e\), temporarily mapping the targeted nuclear configurations onto the electron subspaces, as illustrated in figure~\ref{fig:phase_kickback}(a).

\paragraph{Step 2: Analog \(J_{\text{on}}\) Dynamics.} 
As illustrated in figure~\ref{fig:phase_kickback}(b), the microwave drive is deactivated, and the inter-electron interaction is pulsed to \(J_{\text{on}}\) for a duration \(\tau\). As derived in section~\ref{sec:model}, for the addressed configuration pair, the effective electron detuning is
\[
\Delta_{\text{eff}}(\mathbf m_L,\mathbf m_R) = \Delta_{\mathbf m_L} - \Delta_{\mathbf m_R}.
\]
In the large-detuning regime (\(|\Delta_{\text{eff}}| \gg J_{\text{on}}\)), the transverse flip-flop channels are suppressed~\cite{bravyi2011schrieffer}. The interaction is perturbatively reduced to the truncated longitudinal coupling, generating the analog evolution
\begin{equation}
    U_{\text{ex}} = \exp\left(-i \frac{J_{\text{on}} \tau}{4} Z_e^L Z_e^R\right).
\end{equation}
The eliminated flip-flop channel produces a perturbative effective-Hamiltonian correction \(\delta H_{\rm eff}=\mathcal{O}(J_{\text{on}}^2/|\Delta_{\text{eff}}|)\). We define the accumulated kickback phase as \(\theta_{\text{PK}}=J_{\text{on}}\tau/4\).

\paragraph{Step 3: Pulse-Folded Unmapping.} 
To disentangle the electrons and return them to $\ket{00}_e$, a standard digital operation would apply a second pulse chosen solely to reverse the mapping (see figure~\ref{fig:phase_kickback}(c)). Here, we invoke pulse folding: the unmapping $\pi$-pulses carry programmable microwave phases $\phi_c^L$ and $\phi_c^R$. This completes the closed cyclic trajectory described in section~\ref{sec:intra_cluster}. The unmapping unitary is
\begin{equation}
    U_{\text{unmap}} =
    \bigotimes_{\mu=L,R}
    \left[
    R_{\phi_c^\mu}^{\mu}(\pi) \otimes P_{\mathbf{m}_\mu}
    + \mathbb{I}_e^\mu \otimes (\mathbb{I}_{n}^{\mu} - P_{\mathbf{m}_\mu})
    \right],
\end{equation}
where \(R_{\phi_c}^\mu(\pi)=\exp[-i\pi(X_e^\mu\cos\phi_c^\mu-Y_e^\mu\sin\phi_c^\mu)/2]\). Under the phase convention used in section~\ref{sec:intra_cluster}, the targeted nuclear configuration acquires the local geometric phase \(\gamma_{\mathbf m_\mu}=-\pi+\phi_c^\mu\).

\subsection{Effective Non-Local Unitary}

By tracing out the fully disentangled electron subspace, we obtain the effective unitary evolution acting purely on the nuclear data register. Over this single block, the nuclear states simultaneously accumulate local geometric phases $\gamma_{\mathbf m_\mu}$ and the non-local phase kickback $\theta_{\text{PK}}$.

Specifically, $U_{\text{ex}}$ produces the phase factor $e^{-i\theta_{\text{PK}}}$ when the two electron $Z$-eigenvalues are equal and $e^{+i\theta_{\text{PK}}}$ when they are different (see figure~\ref{fig:phase_kickback}(b)). We map this sign structure back to the nuclear register by defining the configuration sign operator
\begin{equation}
    W_\mu = P_{\mathbf{m}_\mu} - (\mathbb{I}_n^\mu - P_{\mathbf{m}_\mu}) = 2P_{\mathbf{m}_\mu} - \mathbb{I}_n^\mu \quad (\text{for } \mu \in \{L, R\}).
\end{equation}
Thus, \(W_\mu=+1\) on the targeted configuration \(\mathbf m_\mu\), and \(W_\mu=-1\) on all non-targeted configurations. With the electron convention $Z_e\ket{0}_e=+\ket{0}_e$ and $Z_e\ket{1}_e=-\ket{1}_e$, the targeted branch after the mapping pulse possesses an electron eigenvalue $Z_e=-1$, whereas the untargeted branch remains at $Z_e=+1$. The mapped electron eigenvalue is \(-W_\mu\). Because the truncated longitudinal coupling depends on the product $Z_e^L Z_e^R$, the two minus signs cancel, transferring the non-local kickback operator $\exp[-i\theta_{\text{PK}}W_L\otimes W_R]$ directly onto the nuclear register.
The resulting total unitary over one phase-kickback block is
\begin{equation}
    V_{\text{total}} = 
    \left[ \exp( i\gamma_{\mathbf{m}_L} P_{\mathbf{m}_L} )
    \otimes \exp( i\gamma_{\mathbf{m}_R} P_{\mathbf{m}_R} ) \right]
    \exp( -i \theta_{\text{PK}} W_L \otimes W_R ).
    \label{eq:V_total}
\end{equation}

Equation~\eqref{eq:V_total} gives the resulting effective nuclear unitary. The effective Hamiltonian is defined modulo a Floquet quasienergy branch~\cite{shirley1965floquet,goldman2014driven,bukov2015highfrequency,eckardt2015highfrequency}. The analog exchange sets the inter-cluster interaction $\theta_{\text{PK}}W_LW_R$, while the digital microwave phases program the interaction-dressed local phases. 

\section{Native Synthesis of Parity-Filtered Many-Body Ising Networks}
\label{sec:ising_synthesis}

The pulse-folded phase-kickback primitive derived in section~\ref{sec:inter_cluster} provides a configuration-selective unitary in which digital geometric phases $\gamma_{\mathbf{m}_\mu}$ and an analog kickback phase $\theta_{\text{PK}}$ are folded into targeted nuclear configurations in equation~\eqref{eq:V_total}. We now cast this bipartite operation into an effective many-body Ising network description. 

The physical basis of this mapping is that the Walsh-Hadamard transform expands a localized phase-kickback block into a dense many-body Ising network. We detail this transformation in three steps. First, we show how a single phase-kickback trajectory generates inter-cluster entanglement (hyperedges) alongside kickback-induced local offsets. Second, we demonstrate that simultaneously driving antipodal trajectories via multi-tone addressing acts as a parity filter, isolating an even $\otimes$ even backbone in a single $\mathcal{O}(1)$ step. Finally, we show that digital programmability decouples local symmetries from the non-local inter-cluster backbone, enabling customized local parity dressing and calibrated local compensation.

Throughout this section, ``parity-even'' and ``parity-odd'' refer to the operator parity of a local Pauli-$Z$ string under global nuclear-spin inversion on the corresponding cluster, which is equivalent to the Hamming-weight parity of its Walsh index. Cluster-local strings are treated as identity-leg offsets, $\mathcal{Z}_{\vec v}^{L}\otimes\mathbb{I}_n^R$ or $\mathbb{I}_n^L\otimes\mathcal{Z}_{\vec v}^{R}$, whereas inter-cluster hyperedges possess non-identity support on both clusters.

\begin{figure}[htbp]
    \centering
    \includegraphics[width=\textwidth]{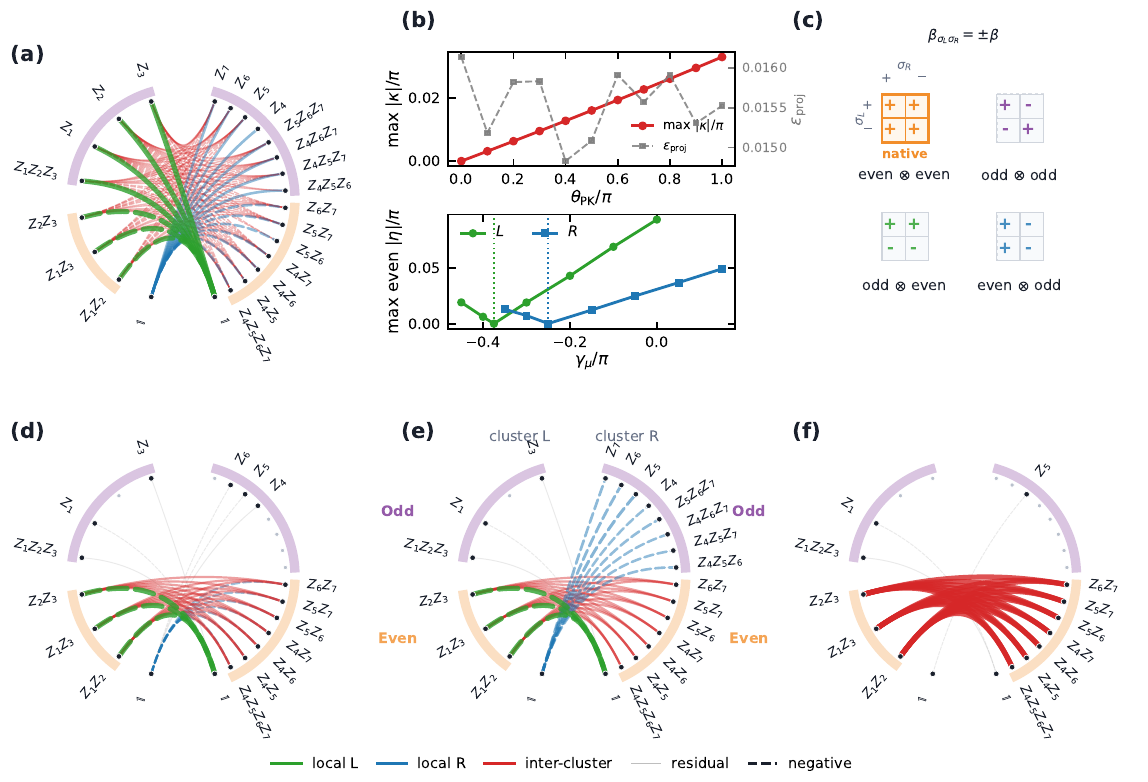}
    \caption{
    \textbf{Pulse-level validation and parity-sector organization of the inter-cluster Ising network.}
    (a) A single trajectory block at \(J_{\rm on}/2\pi=1\) MHz and \(\tau=1\,\mu{\rm s}\) generates an all-to-all many-body Ising network across clusters, with $\gamma_{\mathbf{m}_\mu}$ set to zero.
    (b) Upper: single-trajectory \(J_{\rm on}\) sweep at fixed \(\tau=1\,\mu{\rm s}\). The red trace gives the maximum accumulated inter-cluster coefficient, \(\max|\kappa|/\pi\), with \(\kappa_{\vec v_L,\vec v_R}=T_{\rm block}J_{\vec v_L,\vec v_R}\) and the maximum taken over all genuine inter-cluster sectors; the gray trace gives \(\epsilon_{\rm proj}\). The near-linear dependence on \(\theta_{\rm PK}\) shows continuous tunability of the all-to-all inter-cluster Ising network through \(J_{\rm on}\). Lower: local compensation in the multi-tone addressing even \(\otimes\) even backbone at \(\theta_{\rm PK}/\pi=0.25\). The \(L\) and \(R\) scans plot the largest local parity-even accumulated coefficient, \(\max_{\rm even}|\eta|/\pi\), with \(\eta_{\vec v_\mu}=T_{\rm block}g_{\vec v_\mu}\); the minima mark cancellation of the kickback-induced local parity-even offsets by the geometric phases.
    (c) Algebraic sign patterns for four antipodal trajectories. The all-positive pattern is the native construction simulated in (d-f). Checkerboard, row, and column patterns select odd-odd, odd-even, and even-odd sectors, respectively.
    (d) Native even \(\otimes\) even backbone before local compensation. Local L: even; local R: even.
    (e) Local parity filtering via geometric phases $\gamma_{\mathbf{m}_\mu}$. Local L: even; local R: odd; inter cluster: even $\otimes$ even.
    (f) Compensated local-zero setting, in which the programmed local parity-even offsets are suppressed while residual odd and mixed sectors remain.
    Green and blue links denote local terms, red links denote inter-cluster terms, gray links denote residual components, and dashed links indicate negative coefficients. Chord widths are normalized separately in each panel. Quantitative coefficients are accumulated phases in units of \(\pi\), extracted from the projected \(3+4\)-nucleus simulation described in section~\ref{sec:numerical_validation}.
    }
    \label{fig:ising_network_synthesis}
\end{figure}

\subsection{Single-Trajectory Mapping: Generation of Dense Networks}
\label{sec:single-traj}

For a single addressed trajectory pair \((\mathbf{m}_L,\mathbf{m}_R)\), all factors in equation~\eqref{eq:V_total} are diagonal in the nuclear computational basis. The zeroth-order average Hamiltonian theory (AHT) expansion~\cite{blanes2009magnus,goldman2014driven,bukov2015highfrequency,eckardt2015highfrequency} yields \(V_{\text{total}}=\exp[-i\mathcal{H}_{\text{eff}}^{(0)}T_{\rm block}]\), with
\begin{equation}
    \mathcal{H}_{\text{eff}}^{(0)} = - \frac{\gamma_{\mathbf{m}_L}}{T_{\rm block}} P_{\mathbf{m}_L} - \frac{\gamma_{\mathbf{m}_R}}{T_{\rm block}} P_{\mathbf{m}_R} + \frac{\theta_{\text{PK}}}{T_{\rm block}} W_L \otimes W_R.
\end{equation}
Using the substitution \(W_\mu=2P_{\mathbf{m}_\mu}-\mathbb{I}_n^\mu\), the non-local kickback term expands into a product projector and its identity-leg components
\begin{equation*}
    W_L\otimes W_R
    =
    4P_{\mathbf{m}_L}P_{\mathbf{m}_R}
    -2P_{\mathbf{m}_L}\otimes\mathbb{I}_n^R
    -2\mathbb{I}_n^L\otimes P_{\mathbf{m}_R}
    +\mathbb{I}_n^L\otimes\mathbb{I}_n^R .
\end{equation*}
The effective Hamiltonian thus separates into a global energy shift, cluster-local offsets, and an inter-cluster interaction
\begin{equation}
    \mathcal{H}_{\text{eff}}^{(0)} = E_0 - \alpha_{\mathbf{m}_L} P_{\mathbf{m}_L} - \alpha_{\mathbf{m}_R} P_{\mathbf{m}_R} + \beta_{\mathbf{m}_L,\mathbf{m}_R} P_{\mathbf{m}_L} P_{\mathbf{m}_R},
    \label{eq:H_eff_projector}
\end{equation}
where \(E_0=\theta_{\text{PK}}/T_{\rm block}\), the interaction-dressed local phase is \(\alpha_{\mathbf{m}_\mu}=(\gamma_{\mathbf{m}_\mu}+2\theta_{\text{PK}})/T_{\rm block}\), and \(\beta_{\mathbf{m}_L,\mathbf{m}_R}=4\theta_{\text{PK}}/T_{\rm block}\). 

Applying the Walsh-Hadamard transform to equation~\eqref{eq:H_eff_projector} produces a fully connected Ising network
\begin{align}
    \mathcal{H}_{\text{eff}}^{(0)} =& \bar{E}_0
    + \sum_{\substack{\vec{v}_L\\|\vec{v}_L|>0}} g_{\vec{v}_L} \mathcal{Z}_{\vec{v}_L}^L
    + \sum_{\substack{\vec{v}_R\\|\vec{v}_R|>0}} g_{\vec{v}_R} \mathcal{Z}_{\vec{v}_R}^R
    +
    \sum_{\substack{\vec{v}_L,\vec{v}_R\\|\vec{v}_L|>0,\ |\vec{v}_R|>0}}
    J_{\vec{v}_L, \vec{v}_R}
    \mathcal{Z}_{\vec{v}_L}^L \otimes \mathcal{Z}_{\vec{v}_R}^R.
\label{eq:H_eff_Ising}
\end{align}
The product projector also contributes identity-leg terms. Thus, for \(\bar L=R\) and \(\bar R=L\), the local coefficients are
\begin{equation}
    g_{\vec v_\mu}
    =
    \left(
    -\alpha_{\mathbf m_\mu}
    +\frac{\beta_{\mathbf m_L,\mathbf m_R}}{2^{N_{\bar\mu}}}
    \right)
    \frac{C_{\vec v_\mu}}{2^{N_\mu}},
    \qquad |\vec v_\mu|>0 .
    \label{eq:single_traj_local_coeff}
\end{equation}
where \(C_{\vec v_\mu}=\prod_j(m_j^\mu)^{v_j^\mu}\). The genuine inter-cluster coefficients are given by \(J_{\vec{v}_L, \vec{v}_R} = (\beta_{\mathbf{m}_L,\mathbf{m}_R}/2^{N_L + N_R}) C_{\vec{v}_L} C_{\vec{v}_R}\). Because the configuration projector has finite overlap with all sectors, the resulting inter-cluster \(Z\)-string representation is dense (see figure~\ref{fig:ising_network_synthesis}(a)).  

To isolate specific parity sectors, we consider sequential combinations of antipodal configurations. Let $\sigma_L, \sigma_R \in \{+1, -1\}$ denote the sign choices for the targeted configuration pair $\sigma_L\mathbf{m}_L$ and $\sigma_R\mathbf{m}_R$. Under the Walsh-Hadamard transform, the corresponding projector expands as
\begin{equation}
    P_{\sigma_L\mathbf{m}_L}P_{\sigma_R\mathbf{m}_R}
    =
    \frac{1}{2^{N_L+N_R}}
    \sum_{\vec{v}_L,\vec{v}_R}
    (\sigma_L)^{|\vec{v}_L|}
    (\sigma_R)^{|\vec{v}_R|}
    C_{\vec{v}_L}C_{\vec{v}_R}
    \mathcal{Z}_{\vec{v}_L}^{L}
    \otimes
    \mathcal{Z}_{\vec{v}_R}^{R}.
\end{equation}
The factors $(\sigma_L)^{|\vec{v}_L|}$ and $(\sigma_R)^{|\vec{v}_R|}$ reflect the local spin-inversion parities.

By sequentially executing four single-trajectory blocks for the combinations $(\sigma_L, \sigma_R) \in \{(+,+), (+,-), (-,+), (-,-)\}$, the system undergoes a composite cycle of duration $T_{\rm cyc} = 4T_{\rm block}$. Each trajectory is assigned a programmable weight $\beta_{\sigma_L\sigma_R}=4\theta_{\sigma_L\sigma_R}/T_{\rm cyc}$, which scales the combined inter-cluster tensor $J_{\vec{v}_L, \vec{v}_R}$ by the algebraic filter function
\begin{equation}
    \mathcal{F}(\vec{v}_L, \vec{v}_R) = \sum_{\sigma_L,\sigma_R=\pm1}
    \beta_{\sigma_L\sigma_R}
    (\sigma_L)^{|\vec{v}_L|}
    (\sigma_R)^{|\vec{v}_R|}.
\end{equation}
This filter function enables algebraic selection of cross-parity sectors. For example, a checkerboard pattern ($\beta_{\sigma_L\sigma_R} = \beta \sigma_L \sigma_R$) yields $\mathcal{F}(\vec{v}_L, \vec{v}_R) = 4\beta$ only when both $|\vec{v}_L|$ and $|\vec{v}_R|$ are odd, eliminating all other sectors. This sequential execution realizes the symmetry matrices shown in figure~\ref{fig:ising_network_synthesis}(c) and summarized in table~\ref{tab:cross_parity}.

However, this sequential compilation introduces additional hardware overhead. It extends the total execution time to \(T_{\rm cyc}=4T_{\rm block}\). Furthermore, patterns requiring negative trajectory weights (such as the checkerboard or row patterns) necessitate negative kickback phases ($-\theta_{\text{PK}}$). In physical systems, the kickback phase $\theta_{\text{PK}} = J_{\text{on}}\tau/4$ is intrinsically positive due to the fixed coupling rate $J_{\rm on}$ and positive interaction duration $\tau$. Synthesizing a negative phase requires either dynamical decoupling sequences to invert the interaction sign~\cite{zhou2023robust}, or extending the interaction window to exploit $2\pi$ periodicity ($\tau' \propto 2\pi - \theta_{\text{PK}}$). Both approaches increase susceptibility to decoherence and parasitic leakage. Therefore, while sequential execution provides algebraic completeness, synthesizing negative kickback phases adds significant experimental complexity compared to positive, short-time phase accumulations.

\begin{table}[t]
\caption{Comparison of phase-kickback trajectory combinations and their selected inter-cluster parity sectors. The indices \(\sigma_L,\sigma_R=\pm1\) denote the local antipodal configurations \(\sigma_L\mathbf{m}_L\) and \(\sigma_R\mathbf{m}_R\). The signed four-antipodal combinations correspond to the matrices in figure~\ref{fig:ising_network_synthesis}(c), whereas the equal four-antipodal combination yields the native even \(\otimes\) even backbone.}
\label{tab:cross_parity}
\centering
\begingroup
\setlength{\tabcolsep}{4pt}
\begin{tabular}{@{}lll@{}}
\hline
Trajectory combination & Coefficient pattern & Selected sector \\
\hline
single trajectory & \(\beta_{+,+}=\beta\) & all sectors \\
two globally inverted trajectories & \(\beta_{+,+}=\beta_{-,-}=\beta\) & \shortstack[l]{even \(\otimes\) even +\\odd \(\otimes\) odd} \\
\shortstack[l]{equal four-antipodal\\combination} & \(\beta_{\sigma_L\sigma_R}=\beta\) & even \(\otimes\) even \\
checkerboard pattern & \(\beta_{\sigma_L\sigma_R}=\beta\sigma_L\sigma_R\) & odd \(\otimes\) odd \\
row pattern & \(\beta_{\sigma_L\sigma_R}=\beta\sigma_L\) & odd \(\otimes\) even \\
column pattern & \(\beta_{\sigma_L\sigma_R}=\beta\sigma_R\) & even \(\otimes\) odd \\
\hline
\end{tabular}
\endgroup
\end{table}

\subsection{Hardware-Efficient Parity Filtering via Multi-Tone Addressing}
\label{sec:inter-cluster-parity}

To circumvent the temporal overhead and negative-phase requirements of sequential combinations, we utilize the spectral-inversion symmetry of the system for $\mathcal{O}(1)$ parity filtering. Instead of executing four separate trajectories, we use multi-tone addressing to simultaneously map an antipodal configuration pair, $\mathbf{m}_\mu$ and $-\mathbf{m}_\mu$, to the electron ancilla during a single mapping sequence, as illustrated in figure~\ref{fig:parity_engineering}(a). 

This multi-tone addressing replaces the configuration projector $P_{\mathbf{m}_\mu}$ with an antipodal pair projector
\begin{equation}
    \Pi_{\mathbf{m}_\mu} = P_{\mathbf{m}_\mu} + P_{-\mathbf{m}_\mu}.
\end{equation}
The corresponding sign operator is therefore
\begin{equation}
    W_\mu = 2\Pi_{\mathbf{m}_\mu} - \mathbb{I}_n^\mu = 2(P_{\mathbf{m}_\mu} + P_{-\mathbf{m}_\mu}) - \mathbb{I}_n^\mu.
\end{equation}

When the analog interaction $U_{\text{ex}}=\exp[-i \theta_{\text{PK}} W_L \otimes W_R]$ is applied, the inter-cluster entanglement originates from the tensor product $4\Pi_{\mathbf{m}_L} \otimes \Pi_{\mathbf{m}_R}$. Expanding this product yields
\begin{equation}
    \Pi_{\mathbf{m}_L} \otimes \Pi_{\mathbf{m}_R} = \sum_{\sigma_L=\pm1} \sum_{\sigma_R=\pm1} P_{\sigma_L\mathbf{m}_L} \otimes P_{\sigma_R\mathbf{m}_R}.
    \label{eq:multi-branch}
\end{equation}
Equation~\eqref{eq:multi-branch} shows that a single multi-tone addressing operation is algebraically equivalent to the equal four-antipodal combination discussed in section~\ref{sec:single-traj}. Because all four bipartite configurations are simultaneously mapped to the electron excited state $\ket{11}_e$, the interaction assigns the same positive analog phase $\theta_{\text{PK}}$ to each trajectory. 

This physical indistinguishability enforces the all-positive weight condition ($\beta_{\sigma_L\sigma_R} = \beta_{\text{mt}}$). The leading Floquet Hamiltonian over one multi-tone addressing block can be written directly as
\begin{align}
    \mathcal{H}_{\text{eff,mt}}^{(0)}
    =& E_{\rm mt}
    - \alpha_{\mathbf m_L}P_{\mathbf m_L}
    - \alpha_{-\mathbf m_L}P_{-\mathbf m_L}
    - \alpha_{\mathbf m_R}P_{\mathbf m_R}
    - \alpha_{-\mathbf m_R}P_{-\mathbf m_R}
    + \beta_{\rm mt}\Pi_{\mathbf m_L}\otimes \Pi_{\mathbf m_R},
    \label{eq:H_eff_multitone_projector}
\end{align}
where \(E_{\rm mt}=\theta_{\rm PK}/T_{\rm block}\), \(\alpha_{\pm\mathbf m_\mu}=(\gamma_{\pm\mathbf m_\mu}+2\theta_{\rm PK})/T_{\rm block}\), and \(\beta_{\rm mt}=4\theta_{\rm PK}/T_{\rm block}\). The \(\pm\mathbf m_\mu\) subscripts denote the two antipodal branches addressed in cluster \(\mu\). The symmetric addition of the inverted configurations analytically cancels all odd-parity strings in the pair projector,
\begin{equation}
    \Pi_{\mathbf{m}_\mu} = P_{\mathbf{m}_\mu} + P_{-\mathbf{m}_\mu} = \frac{2}{2^{N_\mu}} \sum_{\substack{\vec{v}_\mu\\|\vec{v}_\mu|\,\mathrm{even}}} C_{\vec{v}_\mu} \mathcal{Z}_{\vec{v}_\mu}^\mu,
    \label{eq:pair_projector_even}
\end{equation}
with \(C_{\vec v_\mu}=\prod_j(m_j^\mu)^{v_j^\mu}\).

Applying the Walsh-Hadamard transform in the same form as equations~\eqref{eq:H_eff_Ising}, ~\eqref{eq:H_eff_multitone_projector} and \eqref{eq:pair_projector_even} gives
\begin{align}
    \mathcal{H}_{\text{eff,mt}}^{(0)}
    =& \bar E_{\rm mt}
    + \sum_{\mu=L,R}
    \sum_{\substack{\vec v_\mu\\|\vec v_\mu|>0}}
    g_{\vec v_\mu}\mathcal Z_{\vec v_\mu}^{\mu}
    +
    \sum_{\substack{\vec v_L,\vec v_R\\|\vec v_L|>0,\ |\vec v_R|>0\\|\vec v_L|\,{\rm even},\ |\vec v_R|\,{\rm even}}}
    J_{\vec v_L,\vec v_R}
    \mathcal Z_{\vec v_L}^{L}\otimes \mathcal Z_{\vec v_R}^{R},
    \label{eq:H_eff_multitone_Ising}
\end{align}
where, for the even sectors appearing in the last sum, the genuine inter-cluster coefficients are
\begin{equation}
    J_{\vec v_L,\vec v_R}
    =
    \frac{4\beta_{\rm mt}}{2^{N_L+N_R}}
    C_{\vec v_L}C_{\vec v_R},
    \label{eq:multi_tone_inter_coeff}
\end{equation}
with all odd-sector inter-cluster coefficients vanishing. Equation~\eqref{eq:multi_tone_inter_coeff} shows that a single phase-kickback block generates only even \(\otimes\) even inter-cluster $Z$-strings. The accompanying cluster-local coefficients \(g_{\vec v_\mu}\) are identity-leg offsets and are analyzed below, in direct analogy with equation~\eqref{eq:single_traj_local_coeff}. Thus the even \(\otimes\) even backbone (the all-positive matrix in figure~\ref{fig:ising_network_synthesis}(c)) is the hardware-native interaction, realized without requiring negative kickback phases.

\subsection{Digital Programmability: Local Symmetry Engineering and Compensation}
\label{subsec:global_parity}

The preceding analysis establishes that the analog phase-kickback trajectory determines the non-local inter-cluster parity backbone. We now detail the role of digital unmapping within the pulse-folded protocol established in section~\ref{sec:inter_cluster}. While the analog interaction imposes a uniform analog kickback phase $\theta_{\text{PK}}$ on the addressed configuration pairs, the configuration-resolved ESR driving provides continuous tunability of the digital geometric phases $\gamma_{\mathbf{m}_\mu}$.

To formulate this digital programmability, we collect the local identity-leg terms in equation~\eqref{eq:H_eff_multitone_Ising}. In direct analogy with equation~\eqref{eq:single_traj_local_coeff}, the cluster-local coefficients are
\begin{equation}
    g_{\vec v_\mu}
    =
    \begin{cases}
    \displaystyle
    \left[
    -\dfrac{\alpha_{\mathbf m_\mu}
    +\alpha_{-\mathbf m_\mu}}{2^{N_\mu}}
    +\dfrac{4\beta_{\rm mt}}{2^{N_L+N_R}}
    \right]
    C_{\vec v_\mu},
    & |\vec v_\mu|>0,\ |\vec v_\mu|\ {\rm even},
    \\[2.0ex]
    \displaystyle
    -\dfrac{\alpha_{\mathbf m_\mu}
    -\alpha_{-\mathbf m_\mu}}{2^{N_\mu}}
    C_{\vec v_\mu},
    & |\vec v_\mu|\ {\rm odd}.
    \end{cases}
    \label{eq:multi_tone_local_coeff}
\end{equation}
The first line contains the kickback-induced even offset generated by \(\Pi_{\mathbf m_L}\otimes\Pi_{\mathbf m_R}\), while the second line is the odd local sector controlled only by the antisymmetric digital phase component. Thus the digital phases do not merely dress an isolated local projector; they also compensate the local offsets from the kickback phase.

Equation~\eqref{eq:multi_tone_local_coeff} defines the mechanism of local symmetry synthesis. The symmetric and antisymmetric components of the interaction-dressed phases determine which local sectors are activated, while the even offset term fixes the compensation point:
\begin{itemize}
    \item \textbf{Local Parity Dressing:} Equal interaction-dressed phases, \(\alpha_{\mathbf{m}_\mu}=\alpha_{-\mathbf{m}_\mu}\), cancel the odd local Walsh strings and leave a local parity-even dressing, as shown in figure~\ref{fig:ising_network_synthesis}(d). An antisymmetric component, \(\alpha_{\mathbf{m}_\mu}-\alpha_{-\mathbf{m}_\mu}\neq 0 \) and $\alpha_{\mathbf{m}_\mu}+\alpha_{-\mathbf{m}_\mu}=
    \dfrac{4\beta_{\rm mt}}{2^{N_L+N_R-N_{\mu}}}
    $, activates the pure local parity-odd strings shown in figure~\ref{fig:ising_network_synthesis}(e). 
    \item \textbf{Exact Local Compensation:} Before digital compensation, the kickback-induced identity-leg offsets manifest as the uncompensated local parity-even terms shown in figure~\ref{fig:ising_network_synthesis}(d). To synthesize an inter-cluster interaction devoid of local field distortions within the leading projector model, the equal local geometric phases must cancel the full local coefficient in equation~\eqref{eq:multi_tone_local_coeff}, including the identity component of the opposite cluster. This gives
    \begin{equation}
        \gamma_{\mathbf{m}_\mu}
        =
        \gamma_{-\mathbf{m}_\mu}
        =
        -2\theta_{\text{PK}}\left(1-\frac{4}{2^{N_{\bar\mu}}}\right),
        \qquad
        \bar L=R,\quad \bar R=L .
        \label{eq:local_compensation_condition}
    \end{equation}
    For the \(N_L=3\), \(N_R=4\) validation system, equation~\eqref{eq:local_compensation_condition} gives \(\gamma_L=-3\theta_{\rm PK}/2\) and \(\gamma_R=-\theta_{\rm PK}\), i.e. \(\gamma_L/\pi=-3/8\) and \(\gamma_R/\pi=-1/4\) at \(\theta_{\rm PK}/\pi=0.25\). This zeroing mechanism is validated by the $\gamma_L$ and $\gamma_R$ sweep in the lower panel of figure~\ref{fig:ising_network_synthesis}(b) and the compensated local-zero setting in figure~\ref{fig:ising_network_synthesis}(f). 
\end{itemize}

\subsection{\texorpdfstring{$\mathcal{O}(1)$}{O(1)} Collective Synthesis vs. Digital Compilation}
\label{subsec:resource_scaling}

Our hybrid architecture supports two distinct programmability regimes: brute-force digital compilation and $\mathcal{O}(1)$ collective symmetry synthesis. In the brute-force regime, if all \(2^{N_\mu}\) configuration-resolved ESR lines are independently addressable, one could construct an arbitrary diagonal unitary via an exponentially large phase table. However, this approach incurs significant waveform-compilation overheads, rendering it impractical for a large, dense ESR spectrum. 

The resource advantage of our scheme lies in the collective multi-tone regime. To contextualize this advantage, consider standard digital quantum simulation. Executing a single many-body rotation \(U_k(\theta) = \exp[-i\theta Z_1Z_2\cdots Z_k]\) typically requires computing the \(k\)-spin parity onto an ancilla via a CNOT ladder, applying a phase rotation, and uncomputing it~\cite{nielsen2010quantum,mansky2023decomposition,vandenberg2020circuit}. Even with ideal all-to-all connectivity, synthesizing just one \(k\)-body term demands \(2(k-1)\) entangling gates. For dense Ising networks on hardware with local connectivity, the SWAP routing overhead increases significantly with the body order \(k\) and the graph density.

Our digital-analog protocol bypasses this term-by-term compilation. At the hardware level, the multi-tone addressing scheme physically implements the antipodal pair projector $\Pi_{\mathbf{m}_\mu}$. Because the Walsh-Hadamard expansion of this operator encompasses Pauli-\(Z\) strings spanning multiple Hamming weights, a single multi-tone cycle generates a correlated, parity-filtered many-body Ising network in $\mathcal{O}(1)$ time. 

The operational overhead is determined solely by the execution time of the single block $T_{\text{block}}$, independent of the interaction order of the synthesized strings. A structural limitation is that this protocol does not provide arbitrary, independent tunability of every individual \(J_{\vec{v}_L,\vec{v}_R}\) coefficient. Instead, it provides a symmetry-programmable approach optimized for scenarios where dense, Walsh-correlated many-body interaction families constitute the target Hamiltonians.

\section{Full System Numerical Validation}
\label{sec:numerical_validation}

To benchmark the collective synthesis and validate the $\mathcal{O}(1)$ parity-filtering mechanism, we simulate the full driven Hamiltonian of equation~\eqref{eq:lab_hamil} for a system comprising two coupled clusters with $N_L=3$ and $N_R=4$, respectively. This pulse-level simulation operates in the full $2^9$ Hilbert space. The numerical model retains all hyperfine couplings, continuous multi-tone addressing fields, and the complete inter-electron Heisenberg interaction.

\begin{table}[t]
\caption{Representative pulse-simulation parameters. The four-trajectory duration assumes sequential execution; a coherent multi-tone addressing scheme would have a waveform-dependent duration. Coherence and stochastic noise are not included in the unitary simulations.}
\label{tab:simulation_parameters}
\centering
\begingroup
\setlength{\tabcolsep}{4pt}
\begin{tabular}{@{}ll@{}}
\hline
Quantity & Value or condition \\
\hline
Nuclear registers & \(N_L=3\), \(N_R=4\) \\
Hyperfine couplings \(A_j^L/2\pi\) & \((40,20,10)\) MHz \\
Hyperfine couplings \(A_j^R/2\pi\) & \((180,44,24,14)\) MHz \\
Minimum simulated ESR-line spacing & \(10\) MHz (\(L\)); \(6\) MHz (\(R\)) \\
Square-pulse duration and Rabi rate & \(T_\pi=1\,\mu{\rm s}\); \(\Omega/2\pi=0.5\) MHz \\
Interaction setting & \(J_{\rm off}=0\); \(J_{\rm on}/2\pi=0\)--\(2\) MHz \\
Interaction window duration & \shortstack[l]{\(\tau=1\,\mu{\rm s}\) for the sweep and native even \(\otimes\) even backbone example;\\\(0.5\,\mu{\rm s}\) for local dressing and compensation} \\
\shortstack[l]{Minimum target-branch\\electron detuning} & \(|\Delta_{\rm eff}|/2\pi=96\) MHz \\
Block times & \shortstack[l]{\(T_{\rm block}=3\,\mu{\rm s}\) for \(\tau=1\,\mu{\rm s}\);\\\(2.5\,\mu{\rm s}\) for \(\tau=0.5\,\mu{\rm s}\)} \\
\hline
\end{tabular}
\endgroup
\end{table}

Table~\ref{tab:simulation_parameters} lists the physical parameters used for the numerical validations presented in figures~\ref{fig:parity_engineering} and~\ref{fig:ising_network_synthesis}. Frequencies are reported after division by \(2\pi\). 

Across the simulated phase-kickback trajectories, the relative off-diagonal Frobenius norm of the nuclear-spin subspace remains below \(4\times10^{-4}\), supporting the diagonal configuration-phase description. Projection loss is primarily observed during the continuous $J_{\text{on}}$ sweep: the normalized unitarity error $\epsilon_{\text{proj}}=\|U_{\rm sub}^\dagger U_{\rm sub}-\mathbb I_n\|_{\rm F}/\sqrt{128}$ ranges from 1.48\% to 1.61\% shown in figure~\ref{fig:ising_network_synthesis}(b), and the largest diagonal-amplitude deviation reaches 1.80\%. The targeted fixed-parameter parity syntheses exhibit normalized projected-unitarity errors between 0.15\% and 0.25\%. These diagnostics quantify the leakage from the projected subspace, indicating that the extracted phase table is not a perfectly unitary nuclear operation.

The continuous diagonal phases are converted to accumulated Walsh coefficients via a \(2^7\)-dimensional Walsh-Hadamard transform. As plotted in figure~\ref{fig:ising_network_synthesis}(b,f), applying the calibrated local compensation settings (\(\gamma_L/\pi=-3/8\) and \(\gamma_R/\pi=-1/4\)) at the operating point \(J_{\rm on}/2\pi=1\) MHz and \(\tau=0.5\,\mu{\rm s}\) (\(\theta_{\rm PK}/\pi=0.25\)) cancels the identity-leg offsets within the ideal projector model. This compensation suppresses the largest programmed local parity-even coefficients to \(3.9\times10^{-5}\pi\) and \(1.3\times10^{-4}\pi\), respectively, while preserving the even \(\otimes\) even inter-cluster backbone.

\section{Conclusion}
\label{sec:conclusion}

We have developed a hybrid digital-analog protocol to efficiently synthesize structured many-body Ising networks in a cluster array system. At the intra-cluster level, dual-pulse sequences provide continuous, independent tunability of the digital geometric phases. By applying this control to an antipodal configuration pair, the system establishes a native local parity filter. To elevate this local symmetry into a non-local graph, the pulse-folded phase-kickback mechanism folds an analog kickback phase into the targeted configurations. Through the Walsh-Hadamard expansion, this operation connects the filtered local configurations into a structured inter-cluster Ising network.

A key structural advantage of this architecture is the decoupling of the inter-cluster parity filter from the intra-cluster parity filter. By simultaneously driving antipodal configurations via multi-tone addressing, the phase-kickback evolution acts as a parity filter, synthesizing a native even $\otimes$ even inter-cluster backbone in a single $\mathcal{O}(1)$ step. Concurrently, the independent tunability of the local digital phases permits the realization of customized intra-cluster parity. This decoupled digital control enables calibrated local compensation, suppressing the kickback-induced local offsets generated by the analog kickback phase to isolate the inter-cluster interactions.

The protocol is therefore symmetry-programmable rather than coefficient-universal. Its resource scaling is dictated by the number of addressed configurations, the single-block duration, and the spectral resolution. Within these operational boundaries, the architecture provides a concrete diagonal layer for parity-filtered Floquet hypergraph models. This structured periodic driving establishes a native experimental platform for exploring non-equilibrium quantum matter. By utilizing the digital geometric phases to introduce programmable local disorder, future work can probe many-body localization and dynamical phase transitions within dense interaction networks. Additionally, the rigid even $\otimes$ even parity conservation naturally enforces $\mathbb{Z}_2$ Gauss's law constraints, offering a hardware-efficient pathway for the quantum simulation of lattice gauge theories and higher-order Floquet phases. Ultimately, realizing these advanced many-body phenomena will require evaluating the long-time dynamics under the physical constraints of decoherence, pulse imperfections, and finite-frequency heating.

\begin{acknowledgments}
We thank Guang-Chong Hu, Yu He, and Hao-Yu Guan for fruitful discussions. This work was supported by the Key-Area Research and Development Program of Guangdong Province (Grant No. 2018B030326001), the Science, Technology and Innovation Commission of Shenzhen Municipality (Grant Nos. JCYJ20170412152620376 and KYTDPT20181011104202253), the Innovation Program for Quantum Science and Technology (2021ZD0301703), Guangdong Major Project of Basic Research (2025B0303000007), Quantum Science and Technology-National Science and Technology Major Project (Grants No. 2024ZD0300400), and the Shenzhen Science and Technology Program (Grant No. KQTD20200820113010023).
\end{acknowledgments}

\section*{Data Availability}
The data that support the findings of this paper are available within the article and its Appendix. The numerical simulation codes are available from the corresponding author upon reasonable request.

\appendix

\section{Derivation of Walsh-Hadamard Relations}
\label{app:walsh_hadamard}

This appendix summarizes the Walsh-Hadamard identities used throughout the main text. Consider a cluster of $N$ nuclear spins with Pauli-$Z$ eigenvalues $m_j=\pm1$. The configuration projector onto a computational-basis state $\mathbf{m}=(m_1,\ldots,m_N)$ is defined as
\begin{equation}
    P_{\mathbf{m}}
    =
    \prod_{j=1}^{N}\frac{1+m_j Z_j}{2}.
\end{equation}
Expanding this product yields
\begin{equation}
    P_{\mathbf{m}}
    =
    \frac{1}{2^N}
    \sum_{\vec{v}\in\{0,1\}^N}
    C_{\mathbf{m}}(\vec{v})\,
    \mathcal{Z}_{\vec{v}},
    \label{app:eq:projector_wh}
\end{equation}
where
\begin{equation}
    C_{\mathbf{m}}(\vec{v})=\prod_{j=1}^{N}m_j^{v_j},
    \qquad
    \mathcal{Z}_{\vec{v}}=\prod_{j=1}^{N}Z_j^{v_j},
    \qquad
    |\vec{v}|=\sum_{j=1}^{N}v_j .
\end{equation}
Under the global nuclear spin-inversion operator \(\mathcal{P}=\prod_j X_j\), the Hamming weight determines the operator parity of the Pauli-$Z$ string: \(\mathcal{P}\mathcal{Z}_{\vec{v}}\mathcal{P}^\dagger=(-1)^{|\vec{v}|}\mathcal{Z}_{\vec{v}}\). Consequently, strings with even (odd) Hamming weights constitute the parity-even (parity-odd) sectors.

For the antipodal configuration $-\mathbf{m}$, the Walsh coefficients satisfy
\begin{equation}
    C_{-\mathbf{m}}(\vec{v})
    =
    \prod_j (-m_j)^{v_j}
    =
    (-1)^{|\vec{v}|}C_{\mathbf{m}}(\vec{v}).
    \label{app:eq:antipodal_rule}
\end{equation}
Consequently, the symmetric and antisymmetric antipodal pair projectors evaluate to
\begin{align}
    P_{\mathbf{m}}+P_{-\mathbf{m}}
    &=
    \frac{2}{2^N}
    \sum_{\substack{\vec{v}\\|\vec{v}|\,\mathrm{even}}}
    C_{\mathbf{m}}(\vec{v})\mathcal{Z}_{\vec{v}},
    \\
    P_{\mathbf{m}}-P_{-\mathbf{m}}
    &=
    \frac{2}{2^N}
    \sum_{\substack{\vec{v}\\|\vec{v}|\,\mathrm{odd}}}
    C_{\mathbf{m}}(\vec{v})\mathcal{Z}_{\vec{v}} .
\end{align}
Therefore, the symmetric addition isolates the local parity-even sector, while the antisymmetric subtraction isolates the local parity-odd sector.

For the bipartite system of two coupled clusters, the product projector associated with the antipodal sign choices $\sigma_L, \sigma_R = \pm1$ expands as
\begin{align}
    P_{\sigma_L\mathbf{m}_L} \otimes P_{\sigma_R\mathbf{m}_R}
    =
    \frac{1}{2^{N_L+N_R}}
    \sum_{\vec{v}_L,\vec{v}_R}
    \sigma_L^{|\vec{v}_L|}
    \sigma_R^{|\vec{v}_R|}
    C_{\mathbf{m}_L}(\vec{v}_L)
    C_{\mathbf{m}_R}(\vec{v}_R)
    \mathcal{Z}^{L}_{\vec{v}_L}
    \otimes
    \mathcal{Z}^{R}_{\vec{v}_R}.
    \label{app:eq:cross_projector}
\end{align}
For a weighted four-antipodal combination,
\begin{equation}
    \sum_{\sigma_L,\sigma_R=\pm1}
    \beta_{\sigma_L\sigma_R}
    P_{\sigma_L\mathbf{m}_L} \otimes P_{\sigma_R\mathbf{m}_R},
\end{equation}
the effective coefficient for the inter-cluster hyperedge $\mathcal{Z}^{L}_{\vec{v}_L} \otimes \mathcal{Z}^{R}_{\vec{v}_R}$ is modulated by the algebraic filter function
\begin{equation}
    \mathcal{F}(\vec{v}_L, \vec{v}_R) = \sum_{\sigma_L,\sigma_R=\pm1}
    \beta_{\sigma_L\sigma_R}
    \sigma_L^{|\vec{v}_L|}
    \sigma_R^{|\vec{v}_R|}.
    \label{app:eq:cross_filter}
\end{equation}

Equation~\eqref{app:eq:cross_filter} directly derives the inter-cluster parity selection rules utilized in section~\ref{sec:ising_synthesis}. Assigning equal weights ($\beta_{\sigma_L\sigma_R}=\beta$) natively isolates the even $\otimes$ even backbone. Alternatively, the checkerboard pattern ($\beta_{\sigma_L\sigma_R}=\beta\sigma_L\sigma_R$) isolates the odd $\otimes$ odd sector, the row pattern ($\beta_{\sigma_L\sigma_R}=\beta\sigma_L$) isolates the odd $\otimes$ even sector, and the column pattern ($\beta_{\sigma_L\sigma_R}=\beta\sigma_R$) isolates the even $\otimes$ odd sector. If only the two globally inverted trajectories, $(\mathbf{m}_L,\mathbf{m}_R)$ and $(-\mathbf{m}_L,-\mathbf{m}_R)$, are combined with equal weights, the filter evaluates to $1+(-1)^{|\vec{v}_L|+|\vec{v}_R|}$. This specific binary combination projects onto the total-even space, retaining both the even $\otimes$ even and odd $\otimes$ odd components.

\section{Walsh Projection of the Leading AC-Stark Background}
\label{app:ac_stark_walsh}

This appendix derives the projection of the leading off-resonant AC-Stark background onto the parity-odd Pauli-$Z$ sector, as introduced in section~\ref{sec:intra_cluster}. Consider a configuration-diagonal background phase evolution
\begin{equation}
    U_{\rm AC}
    \simeq
    \exp\left[
    i\sum_{\mathbf{n}}\phi_{\rm AC}(\mathbf{n})P_{\mathbf{n}}
    \right].
\end{equation}
Adopting the Floquet convention $U = \exp(-i \mathcal{H}_{\text{eff}} T_F)$ from the main text, the corresponding effective Hamiltonian over a single cycle $T_F$ is
\begin{equation}
    \mathcal{H}_{\rm AC}
    =
    -\frac{1}{T_F}
    \sum_{\mathbf{n}}
    \phi_{\rm AC}(\mathbf{n})P_{\mathbf{n}}.
\end{equation}
Expanding the configuration projector $P_{\mathbf{n}}$ in the Walsh-Hadamard basis yields
\begin{equation}
    P_{\mathbf{n}}
    =
    \frac{1}{2^N}
    \sum_{\vec{v}}
    C_{\mathbf{n}}(\vec{v})\mathcal{Z}_{\vec{v}},
    \qquad
    C_{\mathbf{n}}(\vec{v})=\prod_j n_j^{v_j}.
\end{equation}
Consequently, the background Hamiltonian is expressed as
\begin{equation}
    \mathcal{H}_{\rm AC}
    =
    \sum_{\vec{v}}
    h_{\vec{v}}^{\rm AC}\mathcal{Z}_{\vec{v}},
    \qquad
    h_{\vec{v}}^{\rm AC}
    =
    -\frac{1}{T_F 2^N}
    \sum_{\mathbf{n}}
    \phi_{\rm AC}(\mathbf{n})
    C_{\mathbf{n}}(\vec{v}).
\end{equation}
Assuming inversion-symmetric detunings and symmetric pulse envelopes, the leading AC-Stark accumulated phase is approximately antisymmetric under configuration inversion
\begin{equation}
    \phi_{\rm AC}(-\mathbf{n})
    \simeq
    -\phi_{\rm AC}(\mathbf{n}).
\end{equation}
Concurrently, following equation~\eqref{app:eq:antipodal_rule}, the Walsh coefficient satisfies
\begin{equation}
    C_{-\mathbf{n}}(\vec{v})
    =
    (-1)^{|\vec{v}|}
    C_{\mathbf{n}}(\vec{v}).
\end{equation}
Evaluating the sum for $h_{\vec{v}}^{\rm AC}$ by pairing the antipodal configurations $\mathbf{n}$ and $-\mathbf{n}$ yields the effective parity bracket
\begin{equation}
    \phi_{\rm AC}(\mathbf{n})C_{\mathbf{n}}(\vec{v})
    +
    \phi_{\rm AC}(-\mathbf{n})C_{-\mathbf{n}}(\vec{v})
    \simeq
    \phi_{\rm AC}(\mathbf{n})C_{\mathbf{n}}(\vec{v})
    \left[1-(-1)^{|\vec{v}|}\right].
\end{equation}
The term in the square brackets cancels the parity-even coefficients ($|\vec{v}|$ even) at this leading order, suppressing the even-parity components and leaving the parity-odd components. The leading background Hamiltonian is therefore restricted to the parity-odd sector
\begin{equation}
    \mathcal{H}_{\rm AC}^{\rm odd}
    =
    \sum_{\substack{\vec{v}\\|\vec{v}|\,\mathrm{odd}}}
    h_{\vec{v}}^{\rm AC}
    \mathcal{Z}_{\vec{v}}.
\end{equation}
Higher-order parity-breaking corrections emerge only from asymmetric spectral features that violate the exact antisymmetric phase condition.

\bibliographystyle{apsrev4-2}
\bibliography{reference} 
\end{document}